\documentclass[aps,twocolumn,prd,preprintnumbers,amsmath,amssymb,superscriptaddress,nofootinbib]{revtex4-1}
\pdfoutput=1

\usepackage[export]{adjustbox}

 \usepackage{color}
 \usepackage{epsfig}
 \usepackage{ulem}

\definecolor{White}{rgb}{1,1,1}
\definecolor{Red}{rgb}{1,0.1,0}
\definecolor{LightYellow}{rgb}{1,1,.875}
\definecolor{SteelBlue}{rgb}{.273,.508,.703}
\definecolor{navy}{rgb}{0,0,.5}
\definecolor{LightCyan}{rgb}{.875,1,1}
\definecolor{DarkRed}{rgb}{.543,0,0}
\definecolor{HotPink}{rgb}{1,.41,.70}
\definecolor{ForestGreen}{rgb}{.13,.54,.13}
\definecolor{OliveDrab}{rgb}{.42,.55,.14}
\definecolor{MediumBlue}{rgb}{0,0,.80}
\definecolor{RoyalBlue}{rgb}{.25,.41,.88}
\definecolor{DeepSkyBlue}{rgb}{0,.746,1}
\definecolor{Brown}{rgb}{0.545,0.271,0.074}
\definecolor{Purple}{rgb}{0.637,0.285,0.641}

\newcommand{\dis}[1]{\begin{equation}\begin{split}#1\end{split}\end{equation}}
\def\bea{\begin{eqnarray}}
\def\eea{\end{eqnarray}}

\def\vpq{f_{a}}

\begin{document}

\preprint{CTPU-PTC-26-34} 
 
\title{KSVZ Axion-Electron Coupling Revisited}

\author{Kiwoon Choi}
\email{kchoi@ibs.re.kr}
\affiliation{Particle Theory and Cosmology Group, Center for Theoretical Physics of the Universe, 
Institute for Basic Science (IBS), Daejeon 34126, Korea }

\author{Sang Hui Im}
\email{imsanghui@ibs.re.kr}
\affiliation{Particle Theory and Cosmology Group, Center for Theoretical Physics of the Universe, 
Institute for Basic Science (IBS), Daejeon 34126, Korea }

\author{Hyeonseok Seong}
\email{hseong0627@gmail.com}
\affiliation{State Key Laboratory of Dark Matter Physics, Tsung-Dao Lee Institute, Shanghai Jiao Tong University, Shanghai 200240, China}
\affiliation{Key Laboratory for Particle Astrophysics and Cosmology (MOE) \& Shanghai Key Laboratory for Particle Physics and Cosmology, Shanghai Jiao Tong University, Shanghai 200240, China}
\affiliation{Department of Physics and Jockey Club Institute for Advanced Study, The Hong Kong University of Science and Technology, Clear Water Bay, Kowloon, Hong Kong S.A.R., P.R.China}

\author{Huayang Song}
\email{huayangs1990@ibs.re.kr}
\affiliation{Particle Theory and Cosmology Group, Center for Theoretical Physics of the Universe, 
Institute for Basic Science (IBS), Daejeon 34126, Korea }

\begin{abstract} 

We revisit the axion--electron coupling in
Kim--Shifman--Vainshtein--Zakharov (KSVZ) axion models.
Heavy KSVZ quarks radiatively induce an axion--Higgs
coupling at three-loop order through diagrams involving
gluons or electroweak gauge bosons and the top quark,
which in turn generates an axion--electron coupling.
Among these contributions, the gluon--top--Higgs-mediated
contribution can naturally dominate over, or be comparable
to, other contributions, including the well-known two-loop
electroweak contributions arising when KSVZ quarks carry
nonzero electroweak charges, as well as contributions
induced by axion--pion mixing.
We systematically examine all potentially significant
contributions to the axion--electron coupling in KSVZ
models, deriving approximate analytic expressions and
estimating the size of subleading corrections.
We also briefly discuss the phenomenological
implications of our results.
\end{abstract}  

\maketitle

\section{Introduction}

The strong CP problem remains one of the long-standing
puzzles of the Standard Model (SM) of particle physics \cite{Kim:2008hd,DiLuzio:2020wdo}.
One of the most compelling solutions is to promote the
strong CP angle to a dynamical field, known as the
quantum chromodynamics (QCD) axion, which emerges as
the pseudo-Nambu--Goldstone boson associated with the
spontaneous breaking of an anomalous global $U(1)$
symmetry, known as the Peccei--Quinn (PQ) symmetry
\cite{Peccei:1977hh, Weinberg:1977ma, Wilczek:1977pj}.

The original Peccei--Quinn--Weinberg--Wilczek (PQWW)
axion model introduces a second Higgs doublet
\cite{Peccei:1977hh}, with the QCD axion identified
as a CP-odd Higgs boson
\cite{Weinberg:1977ma, Wilczek:1977pj}.
However, this model was soon ruled out by experimental
constraints because its axion decay constant is tied
to the electroweak (EW) scale
\cite{Donnelly:1978ty, Rosenberg:2000wb}.
Subsequently, two classes of invisible axion models
were proposed, in which the axion decay constant can
be much larger than the EW scale.
The Kim--Shifman--Vainshtein--Zakharov (KSVZ) model
introduces a heavy vector-like quark and a PQ-charged
gauge-singlet scalar field
\cite{Kim:1979if, Shifman:1979if}, whereas the
Dine--Fischler--Srednicki--Zhitnitsky (DFSZ) model
extends the two-Higgs-doublet framework of the PQWW
model by introducing an additional PQ-charged
gauge-singlet scalar field
\cite{Dine:1981rt, Zhitnitsky:1980tq}.

Soon after the development of these four-dimensional
field-theoretic invisible axion models, a qualitatively
different class of invisible axions was identified
in the context of string theory \cite{Witten:1984dg,Choi:1985je,Svrcek:2006yi}, subsequently
referred to more generally as extra-dimensional
axions \cite{Reece:2025thc}.
In extra-dimensional axion models, four-dimensional
axions arise as zero modes of higher-dimensional
$p$-form gauge fields.
Their higher-dimensional gauge origin endows them
with distinctive properties compared to conventional
field-theoretic axions, such as KSVZ and DFSZ axions,
particularly with regard to the axion quality problem
\cite{Choi:2003wr,Reece:2025thc,Craig:2024dnl,Choi:2025lkg,Choi:2026kxu} and their low-energy couplings to matter
fields \cite{Choi:2021kuy,Benabou:2026lcu}.

A characteristic feature of KSVZ models is that
the QCD axion couples to SM matter fields,
including quarks, leptons, and the Higgs boson,
only through higher-order radiative corrections
mediated by axion couplings to SM gauge fields,
which are themselves generated by loops of
heavy KSVZ quarks.
In contrast, other classes of axion models,
including DFSZ and extra-dimensional axion models,
can feature tree-level axion couplings to
SM matter fields.
For axion couplings to leptons, this distinction
at the perturbative level persists even at
energies below the QCD scale, making the
axion--electron coupling a particularly useful
probe of the ultraviolet (UV) origin of the
QCD axion \cite{Choi:2021kuy}.
A precise theoretical prediction for the
axion--electron coupling in KSVZ models is
therefore essential both for exploring the
phenomenology of KSVZ axions and for
distinguishing them from other types of
QCD axions.

The axion--electron coupling in KSVZ models was
first computed in \cite{Srednicki:1985xd, Chang:1993gm},
where it was shown to arise from the axion--photon
coupling, which is either radiatively generated by
an electromagnetically charged KSVZ quark or induced
by axion--pion mixing below the QCD scale.
The full contributions mediated by EW gauge bosons,
which arise when the KSVZ quark carries nonzero
EW gauge charges, were subsequently presented in
\cite{Bauer:2017ris, Dessert:2021bkv}.
These contributions to the axion--electron coupling
coefficient $C_e$, to be defined below, can be
parametrically estimated as
\bea
C_e^{\rm EW}&\sim&
c_{\rm EW}\left(\frac{\alpha_{\rm EW}}{\pi}\right)^2
\ln\left(\frac{M_Q}{m_e}\right),
\nonumber \\
C_{e,\rm pion}^{\rm QCD}&\sim&
c_G\left(\frac{\alpha_{\rm em}}{\pi}\right)^2
\ln\left(\frac{4\pi f_\pi}{m_e}\right),
\eea
where $c_{\rm EW}$ and $c_G$ denote the quantized
EW and QCD anomaly coefficients, respectively,
$M_Q$ is the KSVZ quark mass, $f_\pi$ is the pion
decay constant, and $\alpha_{\rm EW}$ and
$\alpha_{\rm em}$ denote the EW and electromagnetic
fine-structure constants, respectively.

More recently, it was pointed out that KSVZ quarks also induce
an axion--electron coupling through the radiative generation
of an axion--Higgs coupling at three-loop order, involving
the KSVZ quarks, gluons, and the top quark
\cite{Bauer:2020jbp, Choi:2021kuy}.
This contribution is enhanced by a double logarithm and
can be parametrically estimated as
\bea
C_{e,\rm Higgs}^{\rm QCD}\,\sim \,c_G
\frac{y_t^2}{4\pi^2}
\left(\frac{\alpha_s}{\pi}\right)^2
\ln^2\left(\frac{M_Q}{m_t}\right),
\eea
where $y_t$ is the top-quark Yukawa coupling and
$\alpha_s$ is the strong fine-structure constant.

Although this gluon--top--Higgs-mediated contribution,
hereafter referred to as the Higgs-mediated QCD
contribution, is suppressed by an additional loop factor
of $y_t^2/4\pi^2$, it benefits from the stronger QCD
coupling and an additional large logarithm.
In particular, the enhancement factor
$(\alpha_s/\alpha_{\mathrm{EW}})^2\ln(M_Q/m_t)$
relative to the EW contribution
$C_e^{\rm EW}$ can compensate for the additional
loop suppression.
Consequently, despite its higher-loop origin,
the Higgs-mediated QCD contribution can naturally
dominate over, or be comparable to, both the EW
and axion--pion-mixing contributions for typical
model parameters.

Furthermore, the contributions mediated by the
KSVZ-quark-induced axion couplings to EW gauge bosons
are absent when the KSVZ quarks are neutral under
the EW gauge group, as in the minimal KSVZ model
with $c_{\rm EW}=0$.
While KSVZ quarks must carry nonzero color charges
to generate the QCD anomaly required to solve
the strong CP problem, their EW quantum numbers
are model-dependent.
The Higgs-mediated QCD contribution is therefore
of particular importance in the minimal KSVZ model,
where it can provide the dominant contribution to
the axion--electron coupling.

Previous analyses of the axion--electron coupling
in KSVZ models, however, remain incomplete in
several respects.
In particular, the potentially dominant contributions
arising from the radiatively generated axion--Higgs
coupling have been investigated primarily through
numerical calculations, without  analytic
expressions that elucidate their underlying structure.
In this paper, we systematically examine all
potentially significant contributions to the
axion--electron coupling in KSVZ models.
We derive renormalization-group (RG)-improved
analytic expressions for the potentially dominant
contributions and estimate the size of subleading
corrections.
We also discuss the phenomenological implications
of our results.

This paper is organized as follows.
In Sec.~\ref{leading}, we identify three potentially
dominant radiative contributions to the axion--electron
coupling in KSVZ models through simple power counting
of loop factors and large logarithms, and derive
RG-improved analytic expressions for these contributions.
We compare their relative importance over a broad
range of KSVZ quark masses, highlighting the significance
of the Higgs-mediated QCD contribution induced by
the axion--gluon coupling required to solve the strong
CP problem.
We also estimate the size of subleading corrections
to the leading contributions.
In Sec.~\ref{sec:summary}, we summarize our results
and discuss their phenomenological implications
for representative KSVZ models, including the
minimal model with EW-singlet KSVZ
quarks and a grand unified theory (GUT)-motivated
model in which the KSVZ quarks form a complete
$SU(5)$ multiplet.
Finally, we conclude in Sec.~\ref{sec:con}.

\section{Radiative Contributions to the Axion–Electron Coupling  \label{leading}}

A defining feature of KSVZ axion models is that all
SM fields are neutral under the PQ symmetry
$U(1)_{\rm PQ}$.
The PQ-charged sector consists of heavy vector-like
quarks $Q$ and a gauge-singlet complex scalar $\sigma$,
whose vacuum expectation value spontaneously breaks
$U(1)_{\rm PQ}$.
At energy scales above the PQ-breaking scale $f_a$,
the Lagrangian describing the PQ sector includes 
\cite{Kim:1979if, Shifman:1979if}
\dis{
{\cal L}_{\rm KSVZ}\ni
\sum_Q y_Q\sigma\bar Q_L Q_R+{\rm h.c.}
-\lambda\left(|\sigma|^2-\frac{f_a^2}{2}\right)^2,
\label{KSVZ_full}
}
which gives rise to the axion-dependent vacuum 
configuration
\dis{
\langle\sigma\rangle=\frac{f_a}{\sqrt{2}}e^{ia/f_a},
} 
where $f_a$ determines the fundamental periodicity
of the axion field, $a\cong a+2\pi f_a$.

Throughout this paper, we assume that physics up to
energy scales of order $f_a$ is adequately described
by the SM supplemented by the PQ sector specified
in Eq.~(\ref{KSVZ_full}).
Our analysis can be readily extended
to scenarios incorporating additional physics beyond
the SM, such as supersymmetric extensions of the
KSVZ model, although a quantitative analysis of
such scenarios would require further investigation
\cite{Choi:2021kuy}.

Assuming that their masses are of comparable magnitude, the heavy KSVZ quarks $Q$ and the massive radial mode of \(\sigma\) can be integrated out at energy scales around \(M_Q=y_Q f_a/\sqrt{2}\). Neglecting flavor-changing axion couplings, the interactions of the axion with SM fields in the resulting low-energy effective theory can be parameterized as \cite{Georgi:1986df}
\dis{
 {\cal L}_a =&\frac{\partial_\mu a}{\vpq}\left[\,\sum_{\psi_i} c_{\psi_i} \psi_i^\dagger \bar{\sigma}^\mu \psi_i
 + c_{H}H^\dagger\overset{\leftrightarrow}{i D^\mu} H\,\right]  \\
 &+ \frac{a}{\vpq} \sum_A \frac{g_A^2}{32 \pi^2} c_A A^{a \mu \nu} \widetilde{A}^a_{\mu \nu} \label{La}
}
where $\psi_i = \{ q_i, u_i^c, d_i^c, \ell_i, e_i^c\} \, (i=1,2,3)$ are the three-generations of left-handed quarks and leptons in the SM, $H$ is the SM Higgs doublet, and $A^{a\mu\nu}\, (A=G, W, B)$ are the SM gauge field strength tensors for  $SU(3)_c \times SU(2)_W \times U(1)_Y$ gauge groups, respectively.
The axion couplings to the SM gauge fields are generated by loops of the heavy KSVZ quarks, with the quantized anomaly coefficients given by
\dis{
 c_A=2 \sum_Q \textrm{tr}(T_A^2 (Q))\quad (A=G,W,B),
}
where $\textrm{tr}(T_A^2(Q))$
denotes the Dynkin index of the representation of $Q$ under the SM gauge group. The integer-valued QCD anomaly coefficient \(c_G\), which determines the axion-gluon coupling, must be nonzero for the axion to solve the strong CP problem, whereas the EW anomaly coefficients  $c_{\rm EW}=(c_W, c_B)$ may vanish.
For instance, in the minimal KSVZ model, where the KSVZ quarks are singlets under the EW gauge group $SU(2)_W\times U(1)_Y$, the anomaly coefficients satisfy $c_W=c_B=0$. In contrast, in GUT-motivated models where the KSVZ quarks form complete $SU(5)$ multiplets, the anomaly coefficients obey the relation $c_G=c_W=3c_B/5$.

In KSVZ axion models, the axion--matter coupling coefficients \(c_{\psi_i}\) and \(c_H\) are radiatively generated at scales below \(M_Q\) through the axion couplings to SM gauge fields characterized by the anomaly coefficients \(c_A=(c_G,c_W,c_B)\). Their low-energy values can therefore be determined by solving the corresponding renormalization group equations (RGEs), subject to the matching conditions:
\dis{
c_{\Phi} \approx 0 \quad (\Phi=\psi_i, H) \quad\textrm{at}\,\, \mu = M_Q.
}


Below the electroweak scale, after integrating out
the Higgs and $Z$ bosons, the effective axion--electron
coupling takes the form
\begin{equation}
\mathcal{L}_{ae}
=C_e\frac{\partial_\mu a}{2f_a}
\bar e\gamma^\mu\gamma_5 e,
\label{ae_derivative}
\end{equation}
where
\begin{equation}
C_e=c_{\ell_1}+c_{e_1^c}-c_H,
\label{Ce}
\end{equation}
with $\ell_1$ and $e_1^c$ denoting the first-generation
left-handed lepton doublet and charged-lepton singlet, respectively.
The contribution proportional to $c_H$ originates
from axion--$Z$ mixing induced by the Higgs vacuum
expectation value through the axion--Higgs coupling
in Eq.~(\ref{La}).
The resulting mixing term, proportional to
$c_H\partial_\mu a\,Z^\mu$, generates the
$c_H$-dependent contribution to $C_e$ upon integrating
out the $Z$ boson.\footnote{Alternatively, the
axion--Higgs coupling $c_H$ can be eliminated by
an axion-dependent rephasing of the SM matter fields
corresponding to a $U(1)_Y$ transformation, with
the gauge fields left unchanged.
In the resulting field basis, the effect of the
original axion--Higgs coupling is absorbed into
the axion--fermion couplings, such that the
combination $C_e=c_{\ell_1}+c_{e_1^c}-c_H$
remains invariant under the field redefinition.}

To evaluate the radiative corrections to the axion--electron
coupling induced by SM interactions, it is sufficient to
consider the $SU(3)_c\times SU(2)_L\times U(1)_Y$ gauge couplings $g_A=(g_s, g_2, g^\prime)$ and the top-quark
Yukawa coupling $y_t$, as contributions involving other
SM couplings are negligibly small. For given axion
couplings to the SM gauge fields characterized by the
anomaly coefficients $c_A=(c_G, c_W, c_B)$, the radiatively induced
axion--electron coupling is generically suppressed by
$n_{\rm loop}$ powers of the loop factors
$g_A^2/(4\pi^2)$ or $y_t^2/(4\pi^2)$, while being
enhanced by $n_{\rm log}$ powers of the large logarithm
$\ln(M_Q/\mu)$, where $\mu$ is at or below the
electroweak scale. For sufficiently large KSVZ quark
masses $M_Q$, each power of this logarithm can compensate
for one power of loop suppression, as commonly assumed
in RG analyses of low-energy observables. The radiative
contributions to the low-energy axion--electron coupling
can then be classified according to an effective
suppression order given by $n_{\rm loop}-n_{\rm log}$.

In this section, we focus on three potentially dominant contributions, all having the minimal effective suppression order $n_{\rm loop}-n_{\rm log}=1$. We derive RG-improved analytic expressions for these contributions and present numerical results illustrating their relative importance as functions of the KSVZ quark mass.

Retaining only the SM gauge interactions and the
top-quark Yukawa coupling, the RGEs governing the
leading radiative contributions to the axion--electron
coupling between the KSVZ quark mass scale $M_Q$
and the EW scale are given by \cite{Choi:2021kuy}
\bea
\frac{d C_e}{d \ln \mu} &\simeq&
-\frac{3y_t^2}{8\pi^2}C_t \nonumber \\
&& -\,\frac{9\alpha_2}{8\pi}
\left(\frac{\alpha_2}{4\pi} c_W\right)
-\frac{15\alpha^\prime}{8\pi}
\left(\frac{\alpha^\prime}{4\pi} c_B\right),
\label{CeRG} \\
\frac{d C_t}{d \ln \mu} &\simeq&
\frac{9y_t^2}{16\pi^2} C_t
-\frac{4\alpha_s}{\pi}
\left(\frac{\alpha_s}{4\pi} c_G\right)
\nonumber \\
&&-\frac{9\alpha_2}{8\pi}
\left(\frac{\alpha_2}{4\pi} c_W\right)
-\frac{17\alpha^\prime}{24\pi}
\left(\frac{\alpha^\prime}{4\pi} c_B\right),
\label{CtRG}
\eea
where the axion--top-quark coupling coefficient $C_t$
is defined as
\begin{equation}
C_t\equiv c_{q_3}+c_{u_3^c}+c_H,
\end{equation}
with $q_3$ and $u_3^c$ denoting the third-generation
left-handed quark doublet and up-type antiquark
singlet, respectively.
Here, $y_t$ is the top-quark Yukawa coupling defined
through $\mathcal{L}\ni y_t H q_3 u_3^c+{\rm h.c.}$,
and the fine-structure constants associated with
the SM gauge interactions are defined as
$\alpha_A=(\alpha_s,\alpha_2,\alpha^\prime)
=(g_s^2,g_2^2,g^{\prime 2})/(4\pi)$.

The first term on the right-hand side of
Eq.~(\ref{CeRG}) describes the one-loop
renormalization of the axion--Higgs coupling
coefficient $c_H$, induced by the axion couplings
$c_{q_3}$, $c_{u_3^c}$, and $c_H$ through the
top-quark Yukawa interaction.
Similarly, the first term on the right-hand side
of Eq.~(\ref{CtRG}) accounts for the one-loop
renormalization of these three axion couplings
through the same Yukawa interaction.
The remaining terms in Eqs.~(\ref{CeRG}) and
(\ref{CtRG}) describe the gauge-mediated
renormalization of the axion--fermion couplings
$c_{\psi_i}$.
These contributions arise from one-loop diagrams
in the effective theory involving the
axion--gauge-boson couplings $\alpha_A c_A/(4\pi)$,
which are themselves generated at one-loop order
by the heavy KSVZ quarks.
To make this two-loop structure in the underlying
KSVZ model manifest, the axion--gauge-boson
couplings are explicitly displayed in parentheses
in the RGEs.

\begin{figure}[ht]
 \centering
 \includegraphics[scale=0.4]{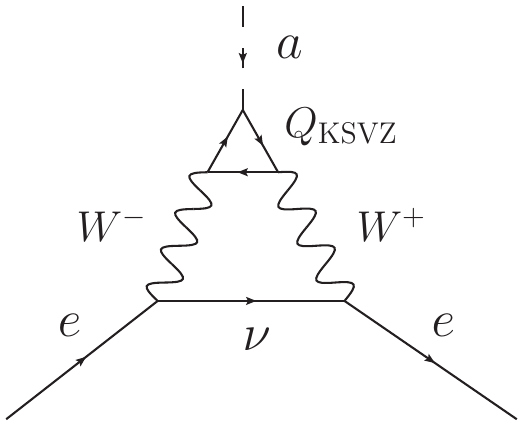} \hspace{0.5cm}
 \includegraphics[scale=0.4]{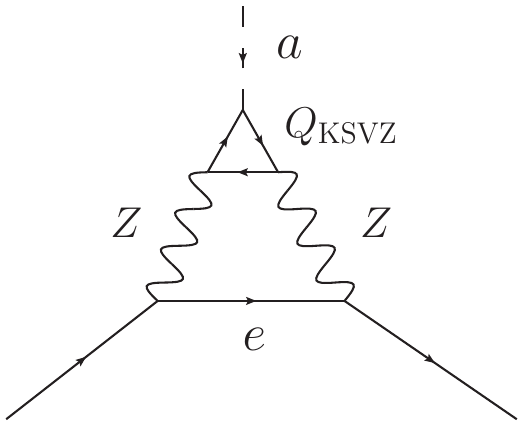}
  \includegraphics[scale=0.4]{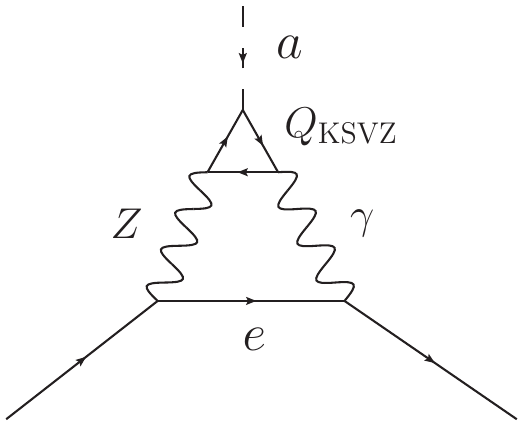} \hspace{0.5cm}
 \includegraphics[scale=0.4]{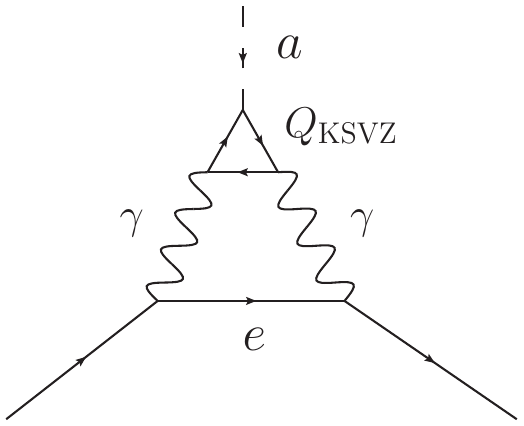}
 \caption{Feynman diagrams for the radiative contributions to the axion-electron coupling arising from the axion couplings to the electroweak gauge bosons.}
 \label{nonmindia}
\end{figure}

The RGEs (\ref{CeRG}) and (\ref{CtRG}) reveal three potentially dominant
contributions to $C_e$.
The first is the direct EW contribution $C_e^{\rm EW}$,
induced by the axion couplings to EW gauge bosons,
as encoded in Eq.~(\ref{CeRG})
and illustrated in Fig.~\ref{nonmindia}.
This contribution is suppressed by two powers
of the loop factor $\alpha_{\rm EW}/\pi$
but enhanced by a single large logarithm
$\ln(M_Q/m_Z)$.

\begin{figure}[ht]
 \centering
 \includegraphics[scale=0.4]{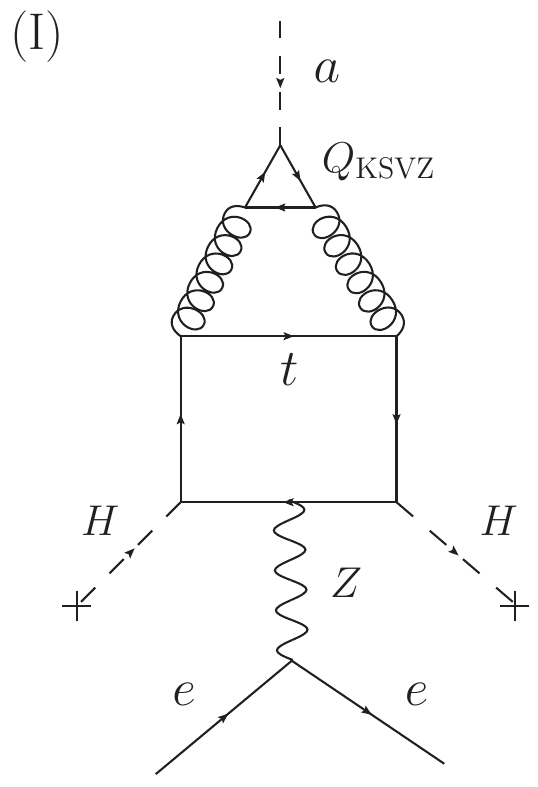} \hspace{0.5cm}
 \includegraphics[scale=0.4]{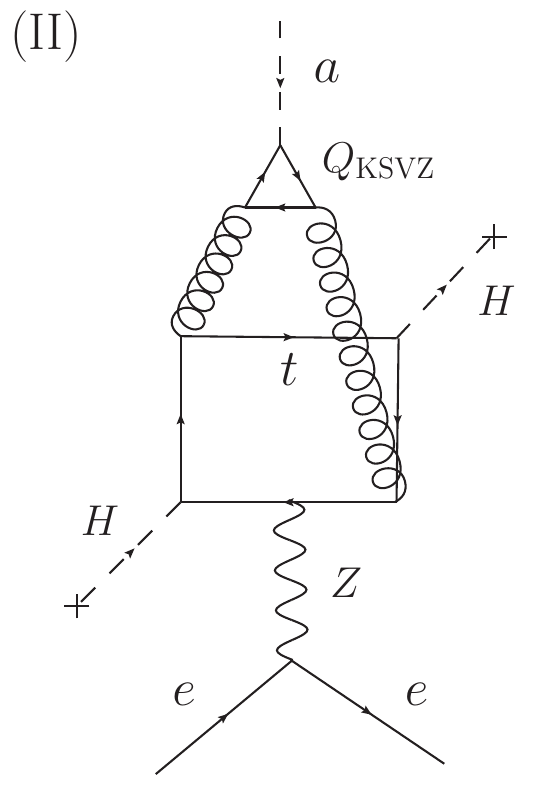}
 \caption{Feynman diagrams for the Higgs-mediated QCD contribution to the axion-electron coupling arising from the axion-gluon coupling. Diagram I gives rise to the leading double log $\ln^2 (M_Q/m_t)$ as well as a NLO single log $\ln (M_Q/m_t)$, while Diagram II yields only a NLO single log contribution. For each diagram, there are three more diagrams where the $Z$ boson line is attached to one of the other top quark lines.}
 \label{diagrams}
\end{figure}

The other two are the Higgs-mediated QCD and EW
contributions, $C_{e,\rm Higgs}^{\rm QCD}$ and
$C_{e,\rm Higgs}^{\rm EW}$, which arise from the
successive radiative generation of $C_t$ by the
axion--gauge-boson couplings, as described by
Eq.~(\ref{CtRG}), and of the axion--Higgs
coupling $c_H$ through the top-quark Yukawa
interaction.
Diagram I in Fig.~\ref{diagrams} illustrates
the physical process generating
$C_{e,\rm Higgs}^{\rm QCD}$, while the analogous
diagram with the gluons replaced by EW gauge
bosons gives rise to $C_{e,\rm Higgs}^{\rm EW}$.
These contributions are suppressed by the
three-loop factors $\alpha_t\alpha_s^2/\pi^3$
and $\alpha_t\alpha_{\rm EW}^2/\pi^3$,
respectively, but are enhanced by a large
double logarithm $\ln^2(M_Q/m_t)$, where
$\alpha_t=y_t^2/(4\pi)$.

An RG-improved analytic expression for
$C_e^{\rm EW}$ was derived in
Ref.~\cite{Dessert:2021bkv}, incorporating
the one-loop running of the EW gauge couplings
from $M_Q$ down to the EW scale, as well as
the logarithmically enhanced contributions
arising from the RG evolution between the
EW scale and the electron mass scale $m_e$,
while neglecting finite threshold corrections
of ${\cal O}(\alpha_{\rm EW}^2/\pi^2)$
at the relevant matching scales.
The resulting expression can be decomposed
into the contributions proportional to
$c_W$ and $c_B$ as
\bea
C_e^{\rm EW}(m_e)
= C_e^{SU(2)_L}+C_e^{U(1)_Y},
\eea
where
\bea
\hskip -0.5cm
\frac{C_e^{SU(2)_L}}{c_W}
&\simeq&
\frac{9}{32\pi^2}
\alpha_2(m_Z)\alpha_2(M_Q)
\ln\frac{M_Q}{m_Z}
\nonumber\\
&+&
\frac{3}{4\pi^2}\alpha_{\rm em}^2
\ln\frac{m_Z}{m_e}
\nonumber\\
&&\hskip -1cm
\simeq 10^{-4}\times
\begin{cases}
7.3 & (M_Q=10^{16}\,\textrm{GeV}),\\
5.1 & (M_Q=10^{10}\,\textrm{GeV}),\\
1.9 & (M_Q=10\,\textrm{TeV}),
\end{cases}
\label{EW_SU2}
\eea
and
\bea
\hskip -0.5cm
\frac{C_e^{U(1)_Y}}{c_B}
&\simeq&
\frac{15}{32\pi^2}
\alpha'(m_Z)\alpha'(M_Q)
\ln\frac{M_Q}{m_Z}
\nonumber\\
&+&
\frac{3}{4\pi^2}\alpha_{\rm em}^2
\ln\frac{m_Z}{m_e}
\nonumber\\
&&\hskip -1cm
\simeq 10^{-4}\times
\begin{cases}
3.0 & (M_Q=10^{16}\,\textrm{GeV}),\\
1.7 & (M_Q=10^{10}\,\textrm{GeV}),\\
0.8 & (M_Q=10\,\textrm{TeV}).
\end{cases}
\label{EW_U1}
\eea
Here $m_Z$ denotes the $Z$-boson mass,
and the EW gauge couplings at the KSVZ
quark mass scale $M_Q$ are determined by
their one-loop RG evolution from $m_Z$:
\bea
\alpha_2(M_Q)
&=&
\alpha_2(m_Z)
\left(
1+\frac{19}{12\pi}\alpha_2(m_Z)
\ln\frac{M_Q}{m_Z}
\right)^{-1},
\nonumber\\
\alpha'(M_Q)
&=&
\alpha'(m_Z)
\left(
1-\frac{41}{12\pi}\alpha'(m_Z)
\ln\frac{M_Q}{m_Z}
\right)^{-1}.
\eea
In obtaining the numerical results in
Eqs.~(\ref{EW_SU2}) and (\ref{EW_U1}),
we have used the values
$\alpha_2(m_Z)=0.034$ and
$\alpha'(m_Z)=0.010$
\cite{ParticleDataGroup:2026mpi}.

The Higgs-mediated QCD contribution
$C_{e,{\rm Higgs}}^{\rm QCD}$ has been discussed
in previous studies
\cite{Bauer:2020jbp, Choi:2021kuy}.
but no analytic expression has been presented.
By integrating the RGEs (\ref{CeRG}) and
(\ref{CtRG}) from the KSVZ quark mass scale
$M_Q$ down to the top-quark mass scale $m_t$,
while incorporating the one-loop running
of $\alpha_s$ and $y_t$, we obtain the
following approximate RG-improved analytic
expression:
\bea
\frac{C_{e,{\rm Higgs}}^{\rm QCD}(m_e)}{c_G}
&\simeq&
\frac{3y_t^2(m_t)}{98\pi^2 \nu}
\left[
1-\frac{\nu}{\nu-1}
\left(\frac{\alpha_s(M_Q)}{\alpha_s(m_t)}\right)
\right.\nonumber\\
&&\left.
+\frac{1}{\nu-1}
\left(\frac{\alpha_s(M_Q)}{\alpha_s(m_t)}\right)^\nu
\right]
\nonumber\\
&&\hskip -2cm \simeq\,
10^{-4}\times
\begin{cases}
11.2 & (M_Q=10^{16}\,{\rm GeV}),\\
7.9 & (M_Q=10^{10}\,{\rm GeV}),\\
1.6 & (M_Q=10\,{\rm TeV}).
\end{cases}
\label{C_e_higgs_qcd}
\eea
Here the exponent $\nu$ parametrizes the
effects of the SM gauge interactions on
the RG evolution of the top-quark Yukawa
coupling.
Approximating the scale-dependent ratios
$\alpha_2/\alpha_s$ and $\alpha'/\alpha_s$
by their values at $\mu=m_t$, we obtain
\bea
\nu
&=&
\frac{8}{7}
+\frac{9}{28}\frac{\alpha_2(m_t)}{\alpha_s(m_t)}
+\frac{17}{84}\frac{\alpha'(m_t)}{\alpha_s(m_t)}
\nonumber\\
&\simeq& 1.3\,. \label{nu}
\eea

Here and throughout the following discussion,
we neglect the multiplicative renormalization
of $C_e$ below $m_t$, as its effect is
numerically negligible.
In obtaining the numerical results in
Eqs.~(\ref{C_e_higgs_qcd}) and (\ref{nu}),
we use 
$\alpha_s(m_t)\simeq 0.11$,
$\alpha_2(m_t)\simeq 0.034$,
$\alpha'(m_t)\simeq 0.010$, and
$y_t(m_t)\simeq 0.94$.
The ratio $\alpha_s(M_Q)/\alpha_s(m_t)$
is determined by the one-loop RG evolution
of the strong gauge coupling:
\bea
\frac{\alpha_s(M_Q)}{\alpha_s(m_t)}
&\simeq&
\left[
1+\frac{7}{2\pi}\alpha_s(m_t)
\ln\left(\frac{M_Q}{m_t}\right)
\right]^{-1}.
\label{alphas}
\eea

The numerical results in Eq.~(\ref{C_e_higgs_qcd})
demonstrate that, despite its higher-loop origin,
the Higgs-mediated QCD contribution
$C_{e,\rm Higgs}^{\rm QCD}$ can be comparable to,
or even dominate over, the direct EW
contribution $C_e^{\rm EW}$ when the QCD and
EW anomaly coefficients are of comparable
magnitude.
This arises from the combined effects of the
strong-coupling enhancement factor
$(\alpha_s/\alpha_{\rm EW})^2$ and an additional
large logarithm, which together compensate for
the extra loop suppression.
Moreover, since a nonzero QCD anomaly is required
to solve the strong CP problem, whereas the
EW anomalies may vanish,
$C_{e,\rm Higgs}^{\rm QCD}$ represents a generic
and unavoidable contribution to the axion--electron
coupling in KSVZ models and can naturally become
its dominant source.

The Higgs-mediated EW contribution
$C_{e,{\rm Higgs}}^{\rm EW}$, on the other hand,
has not been explicitly considered in previous
studies.
By integrating the RGEs (\ref{CeRG}) and
(\ref{CtRG}) from $M_Q$ down to $m_t$,
we obtain the following approximate
RG-improved analytic expression:
\bea
C_{e,{\rm Higgs}}^{\rm EW}(m_e)
=
C_{e,{\rm Higgs}}^{SU(2)_L}
+
C_{e,{\rm Higgs}}^{U(1)_Y},
\eea
where
\bea
\frac{C_{e,{\rm Higgs}}^{SU(2)_L}}{c_W}
&\simeq&
\frac{27y_t^2(m_t)}{1024\pi^4}
\sqrt{\frac{\alpha_s(M_Q)}{\alpha_s(m_t)}}
\ln^2\frac{M_Q}{m_t}
\nonumber\\
&&\hskip -1cm \times
\Big(\alpha_2(m_t)+\alpha_2(M_Q)\Big)
\alpha_2(M_Q)
\nonumber\\
&&\hskip -1.5cm
\simeq 10^{-4}\times
\begin{cases}
1.3 & (M_Q=10^{16}\,\mathrm{GeV}),\\
0.7 & (M_Q=10^{10}\,\mathrm{GeV}),\\
0.07 & (M_Q=10\,\mathrm{TeV}),
\end{cases}
\label{EW_Higgs_SU2}
\eea
and
\bea
\frac{C_{e,{\rm Higgs}}^{U(1)_Y}}{c_B}
&\simeq&
\frac{17y_t^2(m_t)}{512\pi^4}
\sqrt{\frac{\alpha_s(M_Q)}{\alpha_s(m_t)}}
\alpha'(m_t)\alpha'(M_Q)
\ln^2\frac{M_Q}{m_t}
\nonumber\\
&&\hskip -0.5cm
\simeq 10^{-4}\times
\begin{cases}
0.2 & (M_Q=10^{16}\,\mathrm{GeV}),\\
0.07 & (M_Q=10^{10}\,\mathrm{GeV}),\\
0.004 & (M_Q=10\,\mathrm{TeV}).
\end{cases}
\label{EW_Higgs_U1}
\eea 
To obtain these compact analytic expressions,
we have employed simple interpolation formulas
calibrated against numerical solutions of
the RGEs, incorporating the one-loop running
of the SM gauge couplings and  $y_t$.
The resulting analytic approximations agree
with the numerical solutions to within
$5\%$ over the range of KSVZ quark masses
considered here.

Under the power-counting assumption that the
large logarithm $\ln(M_Q/m_t)$ compensates for
the additional loop suppression factor
$y_t^2/(4\pi^2)$, the Higgs-mediated contribution
$C_{e,\rm Higgs}^{\rm EW}$ is formally of the
same order as the direct EW contribution
$C_e^{\rm EW}$. Numerically, however,
Eq.~(\ref{EW_Higgs_SU2}) and Eq.~(\ref{EW_Higgs_U1}) show that
$C_{e,\rm Higgs}^{\rm EW}$ amounts to only
$5$--$20\%$ of $C_e^{\rm EW}$, depending on
the KSVZ quark mass.


In the preceding discussion, we identified three
potentially dominant contributions to the
axion--electron coupling, all characterized by
the minimal effective suppression order
$n_{\rm loop}-n_{\rm log}=1$.
Among these, the Higgs-mediated QCD contribution
$C_{e,\rm Higgs}^{\rm QCD}$ and the direct EW
contribution $C_e^{\rm EW}$ are numerically the
two leading sources of the axion--electron
coupling in KSVZ models.
Additional next-to-leading-order (NLO)
corrections may arise from either extra loop
suppression or reduced logarithmic enhancement
relative to $C_{e,\rm Higgs}^{\rm QCD}$ or
$C_e^{\rm EW}$. Before examining these
corrections, we briefly discuss the well-known
low-energy contribution arising from
axion--pion mixing.

Below the QCD scale, $\mu\sim1\,\mathrm{GeV}$,
the axion--gluon coupling induces an
axion--photon coupling through axion--pion
mixing. This induced axion--photon coupling
subsequently generates an axion--electron
coupling through radiative corrections,
yielding \cite{Srednicki:1985xd,Chang:1993gm}
\bea
\frac{C_{e,\,\textrm{pion}}^{\rm QCD}(m_e)}{c_G}
&\simeq&
-\frac{\alpha_{\rm em}^2}{2\pi^2}
\frac{4+z}{1+z}
\ln\frac{4\pi f_\pi}{m_e}
\nonumber\\
&\simeq&
-0.6\times10^{-4}
\label{api}
\eea
where $f_\pi\simeq92\,\mathrm{MeV}$ is the pion
decay constant and $z=m_u/m_d\simeq0.48$ is
the up-to-down quark mass ratio.
This low-energy contribution is smaller in
magnitude than the Higgs-mediated QCD
contribution $C_{e,\rm Higgs}^{\rm QCD}$
throughout the phenomenologically viable
range of $M_Q$, becoming more than an order
of magnitude smaller for
$M_Q\gtrsim10^8\,\mathrm{GeV}$.

We now turn to NLO corrections characterized
by a higher effective suppression order,
$n_{\rm loop}-n_{\rm log}=2$, arising from
either reduced logarithmic enhancement or
additional loop suppression.
The NLO corrections associated with the
axion--gluon coupling are suppressed relative
to the leading contribution
$C_{e,\rm Higgs}^{\rm QCD}$ by either
$1/\ln(M_Q/m_t)$ or $\alpha_s/\pi$.
Similarly, the NLO corrections associated
with the axion couplings to EW gauge bosons
are suppressed relative to the leading
contribution $C_e^{\rm EW}$ by either
$1/\ln(M_Q/m_e)$ or $\alpha_{\rm EW}/\pi$.
A systematic evaluation of these corrections
would require incorporating higher-order
contributions to the RGEs governing the
evolution of the axion couplings, together
with the relevant threshold corrections
at various matching scales.
Such a comprehensive NLO analysis is beyond
the scope of the present work.

Generically, these NLO corrections are expected
to be at most of order $10\%$ of the corresponding
leading contributions. An exception arises when
$M_Q$ is sufficiently small that corrections
suppressed by one power of the logarithmic
enhancement can become considerably larger
than $10\%$ of the corresponding leading
contributions.
We therefore focus on this relatively low-$M_Q$
regime and estimate two potentially important
NLO corrections, $\Delta C_{e,{\rm Higgs}}^{\rm QCD}$
and $\Delta C_e^{\rm EW}$, which are suppressed
by one power of the logarithmic enhancement
relative to their corresponding leading
contributions.

To assess their relative importance, we adopt
a simplified approach in which the ratios
$\Delta C_{e,{\rm Higgs}}^{\rm QCD}/
C_{e,{\rm Higgs}}^{\rm QCD}$ and
$\Delta C_e^{\rm EW}/C_e^{\rm EW}$ are
evaluated in the fixed-coupling approximation,
neglecting the running of the relevant gauge
and Yukawa couplings.
For the EW contributions, the effects of
coupling running are relatively mild, so
this approximation is expected to provide
reasonably accurate estimates.
For the QCD contributions, on the other hand,
the RG-improved expression for
$C_{e,\rm Higgs}^{\rm QCD}$ in
Eq.~(\ref{C_e_higgs_qcd}) shows that
the running of $\alpha_s$ and $y_t$
can have a substantial impact, particularly
for large values of $M_Q$.
Nevertheless, the effects of coupling running
may largely cancel in the ratio of the
NLO correction to the corresponding leading
contribution.
The fixed-coupling approximation may therefore
provide a reasonable estimate of this ratio
even for the QCD contribution, particularly
in the low-$M_Q$ regime, where the effects
of coupling running are less pronounced. 
A further advantage of this approximation
is that it allows us to clearly separate
the NLO corrections suppressed by one power
of the large logarithm from those suppressed
by additional loop factors such as
$\alpha_s/\pi$ or $\alpha_{\rm EW}/\pi$,
while avoiding the complications associated
with the renormalization-scheme-dependent
separation of higher-order RG contributions
and finite threshold corrections.

The ratio
$\Delta C_{e,{\rm Higgs}}^{\rm QCD}/
C_{e,{\rm Higgs}}^{\rm QCD}$
can be readily evaluated in the fixed-coupling
approximation by computing the finite
one-particle-irreducible (1PI) amplitude
associated with the axion--Higgs coupling
coefficient $c_H$ in the underlying KSVZ model.
This amplitude arises from the three-loop
Feynman diagrams shown in Fig.~\ref{diagrams}
and is evaluated in the limit where the
external momenta are much smaller than $m_t$.
In this limit, the double-logarithmic part
of the amplitude reproduces the leading
contribution $C_{e,{\rm Higgs}}^{\rm QCD}$,
whereas the single-logarithmic part determines
the NLO correction
$\Delta C_{e,{\rm Higgs}}^{\rm QCD}$,
both evaluated with fixed gauge and Yukawa
couplings.\footnote{
The fixed-coupling result for
$C_{e,{\rm Higgs}}^{\rm QCD}$ can also be
obtained by expanding the RG-improved
expression in Eq.~(\ref{C_e_higgs_qcd})
in powers of $\alpha_s\ln(M_Q/m_t)$
and retaining the leading nonvanishing term.}
We thus obtain
\bea
\left(
\frac{\Delta C_{e,{\rm Higgs}}^{\rm QCD}}
{C_{e,{\rm Higgs}}^{\rm QCD}}
\right)_0
\simeq
\frac{4}{3\ln(M_Q/m_t)},
\eea
where the subscript $0$ denotes the
fixed-coupling approximation.

This result shows that the NLO correction
$\Delta C_{e,{\rm Higgs}}^{\rm QCD}$
can exceed $10\%$ of the leading contribution
$C_{e,{\rm Higgs}}^{\rm QCD}$
for $M_Q\lesssim 10^8\,\mathrm{GeV}$,
reaching approximately $30\%$ at
$M_Q=10^4\,\mathrm{GeV}$.
Combining this estimate with the RG-improved
numerical result for
$C_{e,{\rm Higgs}}^{\rm QCD}$
in Eq.~(\ref{C_e_higgs_qcd}), we find that
$\Delta C_{e,{\rm Higgs}}^{\rm QCD}$
can be comparable in magnitude to the
axion--pion-mixing contribution
$C_{e,{\rm pion}}^{\rm QCD}$,
but with the opposite sign,
for $M_Q\lesssim 10^8\,\mathrm{GeV}$.
The two contributions can therefore
partially cancel, suggesting that their
combined effect remains at the level of
$10\%$ of
$C_{e,{\rm Higgs}}^{\rm QCD}$
even for KSVZ quark masses well below $10^8$ GeV.

Similarly, the leading EW contribution
$C_e^{\rm EW}$ and its NLO correction
$\Delta C_e^{\rm EW}$ can be evaluated
in the fixed-coupling approximation
by computing the finite one-particle-irreducible
(1PI) amplitude for the axion--electron
coupling in the underlying KSVZ model,
arising from the two-loop Feynman diagrams
shown in Fig.~\ref{nonmindia}.
This calculation reproduces the leading
contribution $C_e^{\rm EW}$ in
Eq.~(\ref{EW_Higgs_SU2}) and Eq.~(\ref{EW_Higgs_U1}) in the fixed-coupling limit
and yields the NLO correction
\bea
\left(\Delta C_e^{\rm EW}\right)_0
=
\left(\Delta C_e^{SU(2)_L}\right)_0
+
\left(\Delta C_e^{U(1)_Y}\right)_0,
\eea
where
\bea
\left(
\frac{\Delta C_e^{SU(2)_L}}{c_W}
\right)_0
&\simeq&
\frac{3}{8\pi^2}
\left(
\frac{3}{8}\alpha_2^2
+\frac{1}{2}\alpha_2\alpha_{\rm em}
-\alpha_{\rm em}^2
\right)
\nonumber\\
&\simeq&
10^{-4}\times 0.19
\eea
and
\bea
\left(
\frac{\Delta C_e^{U(1)_Y}}{c_B}
\right)_0
&\simeq&
\frac{3}{8\pi^2}
\left(
\frac{5}{8}\alpha'^2
+\frac{3}{2}\alpha'\alpha_{\rm em}
-\alpha_{\rm em}^2
\right)
\nonumber\\
&\simeq&
10^{-4}\times 0.05
\eea
For these numerical estimates, we have
used the EW gauge couplings evaluated
at $\mu=m_Z$.
For each of the $SU(2)_L$ and $U(1)_Y$
contributions, the NLO correction remains
below $10\%$ of the corresponding leading
EW contribution for
$M_Q\gtrsim 10^4\,\mathrm{GeV}$,
with its relative size decreasing to
a few percent for
$M_Q\gtrsim 10^{10}\,\mathrm{GeV}$.

\section{Summary and Phenomenological implications} \label{sec:summary}

Combining the results obtained in the
previous section, the total axion--electron
coupling induced by the axion--gluon interaction
in KSVZ axion models can be expressed as
\bea
\hskip -0.2cm
C_{e,{\rm total}}^{\rm QCD}(m_e)
= C_{e,{\rm Higgs}}^{\rm QCD}
+\Delta C_{e,{\rm Higgs}}^{\rm QCD}
+C_{e,{\rm pion}}^{\rm QCD}
+\cdots,
\eea
where the ellipsis denotes additional
neglected subleading contributions,
which are expected to be at most
of order $10\%$ of
$C_{e,{\rm Higgs}}^{\rm QCD}$
over the relevant range of $M_Q$.

As discussed in the previous section,
the ratio
$\Delta C_{e,{\rm Higgs}}^{\rm QCD}/
C_{e,{\rm Higgs}}^{\rm QCD}$
can exceed $10\%$ for
$M_Q\lesssim 10^8\,\mathrm{GeV}$.
In this mass range, however, the NLO correction
$\Delta C_{e,{\rm Higgs}}^{\rm QCD}$
and the axion--pion-mixing contribution
$C_{e,{\rm pion}}^{\rm QCD}$
can be comparable in magnitude but opposite
in sign.
The resulting numerical cancellation
can reduce their combined contribution
to the level of $10\%$ or less of
$C_{e,{\rm Higgs}}^{\rm QCD}$,
even for relatively small $M_Q$.
This observation suggests that the total
axion--electron coupling induced by the
axion--gluon interaction can be well
approximated by the RG-improved leading
Higgs-mediated contribution,
\bea
C_{e,{\rm total}}^{\rm QCD}(m_e)
\approx C_{e,{\rm Higgs}}^{\rm QCD},
\label{CeQCD_total}
\eea
with an estimated theoretical uncertainty
of order $10\%$ over the relevant range
of $M_Q$, which is expected to decrease
as $M_Q$ increases.

Similarly, the total axion--electron
coupling induced by the axion couplings
to EW gauge bosons can be expressed as
\bea
\hskip -0.3cm 
C_{e,{\rm total}}^{\rm EW}(m_e)
&=& C_e^{\rm EW}
+C_{e,{\rm Higgs}}^{\rm EW}
+\Delta C_e^{\rm EW}
+\cdots,
\eea
where the ellipsis again denotes
additional neglected subleading contributions.
The NLO correction $\Delta C_e^{\rm EW}$
and other subleading contributions
are expected to remain below $10\%$
of the leading EW contribution $C_e^{\rm EW}$,
with their relative importance decreasing
to the level of a few percent for
$M_Q\gtrsim 10^{10}\,\mathrm{GeV}$.
By contrast, the Higgs-mediated
double-logarithmic contribution
$C_{e,{\rm Higgs}}^{\rm EW}$
becomes increasingly important
at large $M_Q$, exceeding $10\%$
of $C_e^{\rm EW}$ for
$M_Q\gtrsim 10^{10}\,\mathrm{GeV}$.
These observations suggest that
the total EW-induced axion--electron
coupling can be well approximated by
\bea
C_{e,{\rm total}}^{\rm EW}(m_e)
\approx C_e^{\rm EW}
+C_{e,{\rm Higgs}}^{\rm EW}, \label{CeEW_total}
\eea
with an estimated theoretical uncertainty
of order $10\%$,
decreasing to the level of a few percent
for $M_Q\gtrsim 10^{10}\,\mathrm{GeV}$.

\begin{figure}[ht]
 \centering
 \hspace{-0.5cm} \includegraphics[scale=0.37]{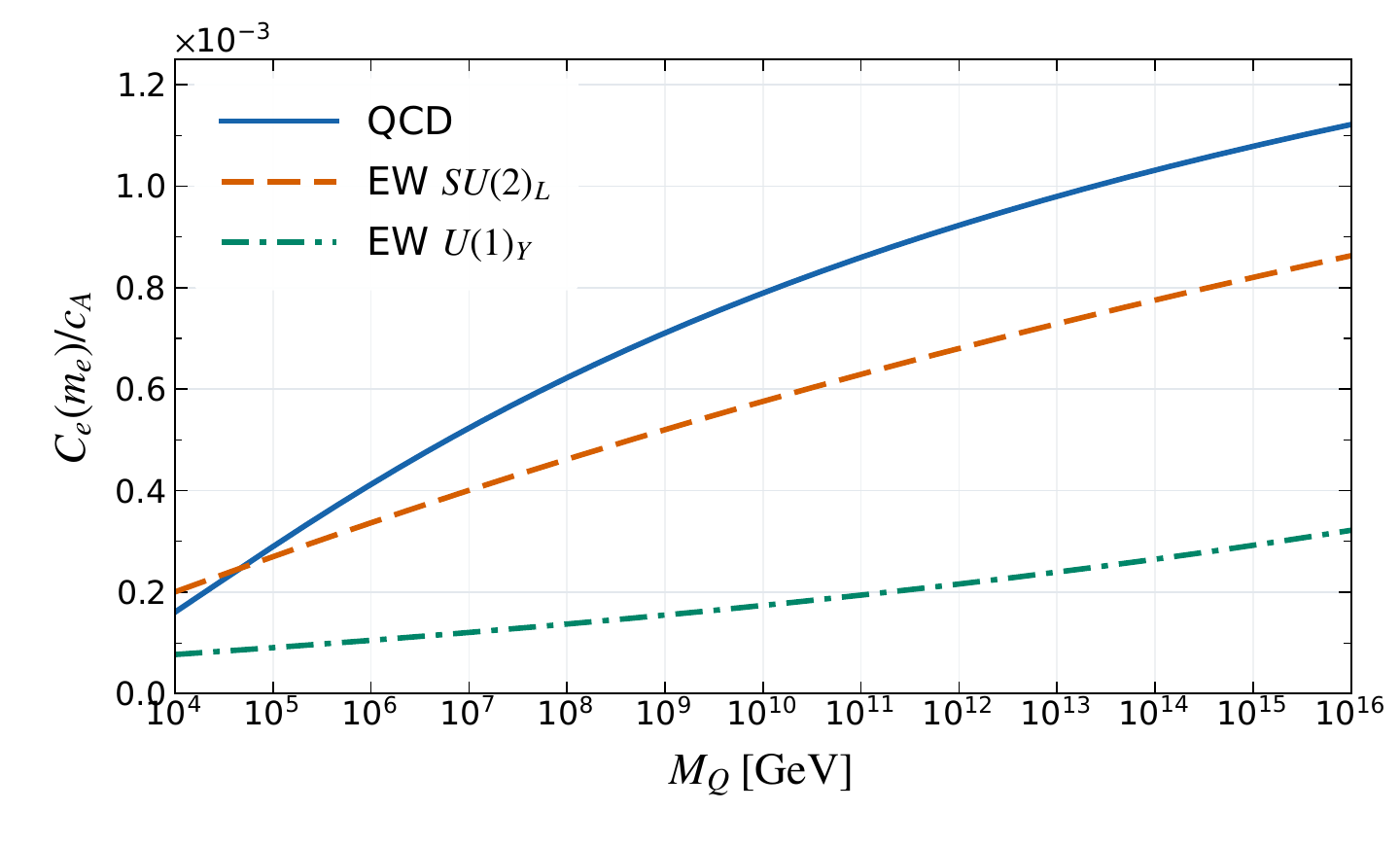}
 \vspace{-0.8cm}
 \caption{Individual contributions to the axion--electron
coupling in KSVZ axion models radiatively
generated by the axion couplings to SM gauge
bosons, normalized by the corresponding anomaly
coefficients $c_A$ ($A=G,W,B$), as functions
of the KSVZ quark mass $M_Q$.
The solid, dashed, and dot-dashed lines
represent the contributions induced by the
axion couplings to gluons, $SU(2)_L$ gauge
bosons, and $U(1)_Y$ gauge bosons, respectively.
The minimal contribution induced by the
axion--gluon coupling exceeds each of the
electroweak contributions for
$M_Q\gtrsim 100\,{\rm TeV}$.
As discussed in the text, the theoretical
uncertainties associated with subleading
corrections are expected to be at the level
of $10\%$ or less.}
 \label{KSVZ_Ce}
\end{figure}

Fig.~\ref{KSVZ_Ce} shows the individual
contributions to the axion--electron coupling
$C_e$ in KSVZ axion models as functions of
the KSVZ quark mass $M_Q$.
These contributions are evaluated using the
approximations given in Eqs.~(\ref{CeQCD_total})
and (\ref{CeEW_total}) and normalized by
their corresponding anomaly coefficients
$c_A$ ($A=G,W,B$).
The solid line represents the contribution
induced by the axion--gluon coupling,
while the other two lines represent
the contributions induced by the axion
couplings to the $SU(2)_L$ and $U(1)_Y$
gauge bosons, respectively.

Finally, let us discuss some phenomenological
implications of our results.
For the QCD axion, the axion mass is determined
by the axion--gluon coupling as
\dis{
m_a \simeq c_G
\frac{\sqrt{z}}{1+z}
\frac{f_\pi m_\pi}{f_a},
}
where $z=m_u/m_d\simeq 0.48$ is the
up-to-down quark mass ratio and
$f_\pi\simeq 92\,\mathrm{MeV}$ is the
pion decay constant.
At low energies relevant to axion searches,
the derivative axion--electron interaction
in Eq.~(\ref{ae_derivative}) can be effectively
described by the pseudoscalar interaction
\bea
{\cal L}_{ae}
= i g_{ae}\,a\bar e\gamma_5 e,
\eea
with the dimensionless coupling
\bea
g_{ae}=\frac{m_e}{f_a}C_e.
\eea
It is then useful to consider the
axion--electron coupling-to-mass ratio,
in which the explicit dependence on the
axion decay constant $f_a$ cancels:
\bea
\frac{g_{ae}}{m_a}
\simeq
\frac{1+z}{\sqrt{z}}
\frac{m_e}{f_\pi m_\pi}
\frac{C_e}{c_G}.
\eea
Using the results obtained in the preceding
sections, we can express the ratio $C_e/c_G$,
which determines $g_{ae}/m_a$, in terms of
the KSVZ quark mass $M_Q$ and the anomaly
coefficient ratios $c_W/c_G$ and $c_B/c_G$ as
\bea
\left(\frac{C_e}{c_G}\right)_{\rm KSVZ}
&\approx&
\frac{C_{e,{\rm Higgs}}^{\rm QCD}}{c_G}
+\frac{c_W}{c_G}
\left(
\frac{C_e^{SU(2)_L}}{c_W}
+\frac{C_{e,{\rm Higgs}}^{SU(2)_L}}{c_W}
\right)
\nonumber \\
&&+\,
\frac{c_B}{c_G}
\left(
\frac{C_e^{U(1)_Y}}{c_B}
+\frac{C_{e,{\rm Higgs}}^{U(1)_Y}}{c_B}
\right)
\nonumber \\
&\sim  & {\cal O}(10^{-4}\mbox{--}10^{-3}),
\label{Ce_cG}
\eea
where the normalized contributions
$C_{e,{\rm Higgs}}^{\rm QCD}/c_G$,
$C_e^{SU(2)_L}/c_W$,
$C_{e,{\rm Higgs}}^{SU(2)_L}/c_W$,
$C_e^{U(1)_Y}/c_B$, and
$C_{e,{\rm Higgs}}^{U(1)_Y}/c_B$
are functions of $M_Q$, given by the
RG-improved analytic expressions in
Eqs.~(\ref{C_e_higgs_qcd}), (\ref{EW_SU2}), (\ref{EW_Higgs_SU2}),
(\ref{EW_U1}), and (\ref{EW_Higgs_U1}), respectively.
The above order-of-magnitude estimate
applies to typical KSVZ models with
anomaly coefficient ratios of order unity
or smaller, in the absence of accidental
cancellations.

\begin{figure}[ht]
 \centering
 \hspace{-0.5cm} \includegraphics[scale=0.35]{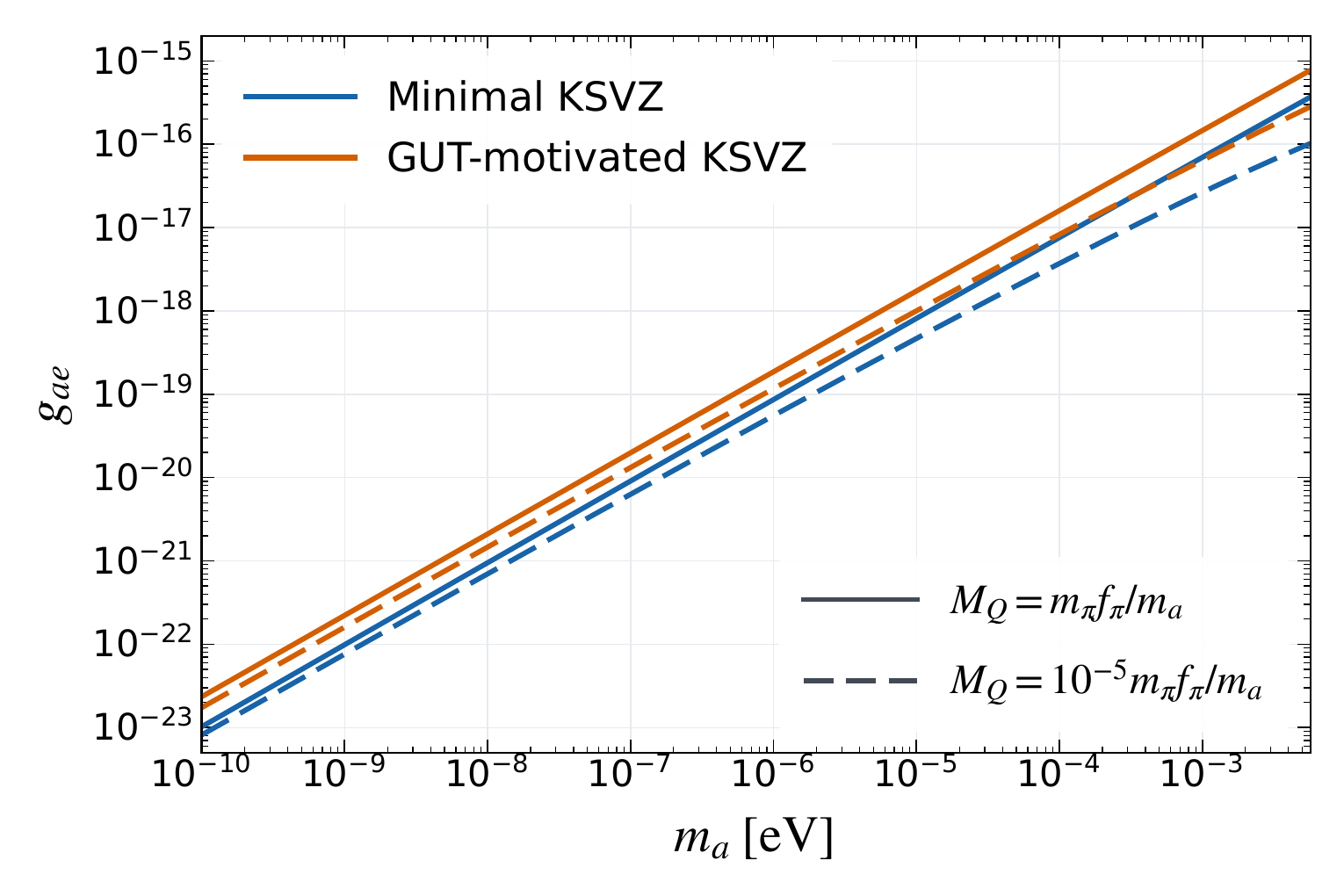}
 \vspace{-0.8cm}
 \caption{The axion-electron coupling $g_{ae} = C_e m_e/f_a$ for QCD axion mass $m_a$ in the minimal KSVZ model ($c_W=c_B=0$) and the GUT-motivated KSVZ model ($c_G=c_W=3c_B/5$). The KSVZ quark mass $M_Q$ is chosen to be $m_\pi f_\pi/m_a \sim {\cal O}(f_a)$ for the solid line and $10^{-5} m_\pi f_\pi/m_a \sim {\cal O}(10^{-5} f_a)$ for the dashed line.}
 \label{KSVZ_gae}
\end{figure}

In Fig. \ref{KSVZ_gae}, we show $g_{ae}$ as a function of the QCD axion mass $m_a$. The relation between $g_{ae}$ and $m_a$ is governed by the ratio in Eq. (\ref{Ce_cG}), which depends on the KSVZ quark mass scale $M_Q$ and the anomaly coefficient ratios $c_W/c_G$ and $c_B/c_G$. For this plot, we adopt two representative choices for the KSVZ quark mass, $M_Q=m_\pi f_\pi/m_a\sim{\cal O}(f_a)$ and $M_Q=10^{-5}m_\pi f_\pi/m_a\sim{\cal O}(10^{-5}f_a)$, corresponding to KSVZ Yukawa couplings of $y_Q\sim{\cal O}(1)$ and ${\cal O}(10^{-5})$, respectively, in Eq. (\ref{KSVZ_full}). For the anomaly coefficient ratios, we consider two well-motivated benchmark KSVZ models: the minimal model with electroweak-singlet KSVZ quarks, for which $c_W=c_B=0$, and a GUT-motivated model in which the heavy KSVZ fermions form complete $SU(5)$ multiplets, yielding $c_G=c_W=3c_B/5$.

It is instructive to compare the result in
Eq.~(\ref{Ce_cG}) with the predictions of
other classes of axion models, such as DFSZ
axion models and extra-dimensional axion models
arising from string compactifications, in which
the axion can have a tree-level coupling to
electrons.
Typical estimates of the tree-level axion--electron
coupling coefficients in these models are given
by \cite{Choi:2021kuy}
\bea
\left(C_e\right)_{\rm DFSZ}
&\simeq& 2\sin^2\beta
= {\cal O}(1),
\nonumber \\
\left(C_e\right)_{\rm string}
&\sim& \frac{1}{S_{\rm ins}}
\sim \frac{g_{\rm GUT}^2}{8\pi^2}
= {\cal O}(10^{-2}),
\label{stringCe}
\eea
where $\tan\beta=\langle H_u\rangle/
\langle H_d\rangle$ is the ratio of the
vacuum expectation values of the two Higgs
doublets in the DFSZ model,
$S_{\rm ins}$ denotes the Euclidean action
of the instanton associated with the
string-theoretic axion under consideration,
and $g_{\rm GUT}$ is the unified gauge
coupling at the GUT scale.

The estimates in Eq.~(\ref{stringCe}) suggest
that DFSZ axion models typically predict
significantly larger values of the axion--electron
coupling-to-mass ratio $g_{ae}/m_a$ than either
KSVZ or string-theoretic extra-dimensional
axion models.
String-theoretic axions, in turn, typically
predict larger values of $g_{ae}/m_a$ than
KSVZ axions, in some cases by an order of
magnitude or more.
However, this latter hierarchy can disappear
in certain string compactifications in which
the axion--electron coupling is subject to
a model-dependent suppression  \cite{Choi:2021kuy}, leading
to values of $g_{ae}/m_a$ comparable to
those predicted by KSVZ models.
Despite this possible overlap, the hierarchical
pattern of $g_{ae}/m_a$ predicted by these
three classes of axion models reflects the
different origins of their axion--electron
couplings.
An experimental determination of $g_{ae}/m_a$
could therefore provide a powerful means of
discriminating among these axion scenarios,
making the axion--electron coupling an
important probe of the ultraviolet (UV)
origin of the QCD axion.

\begin{figure}[ht]
 \centering
 \hspace{-0.5cm} \includegraphics[scale=0.33]{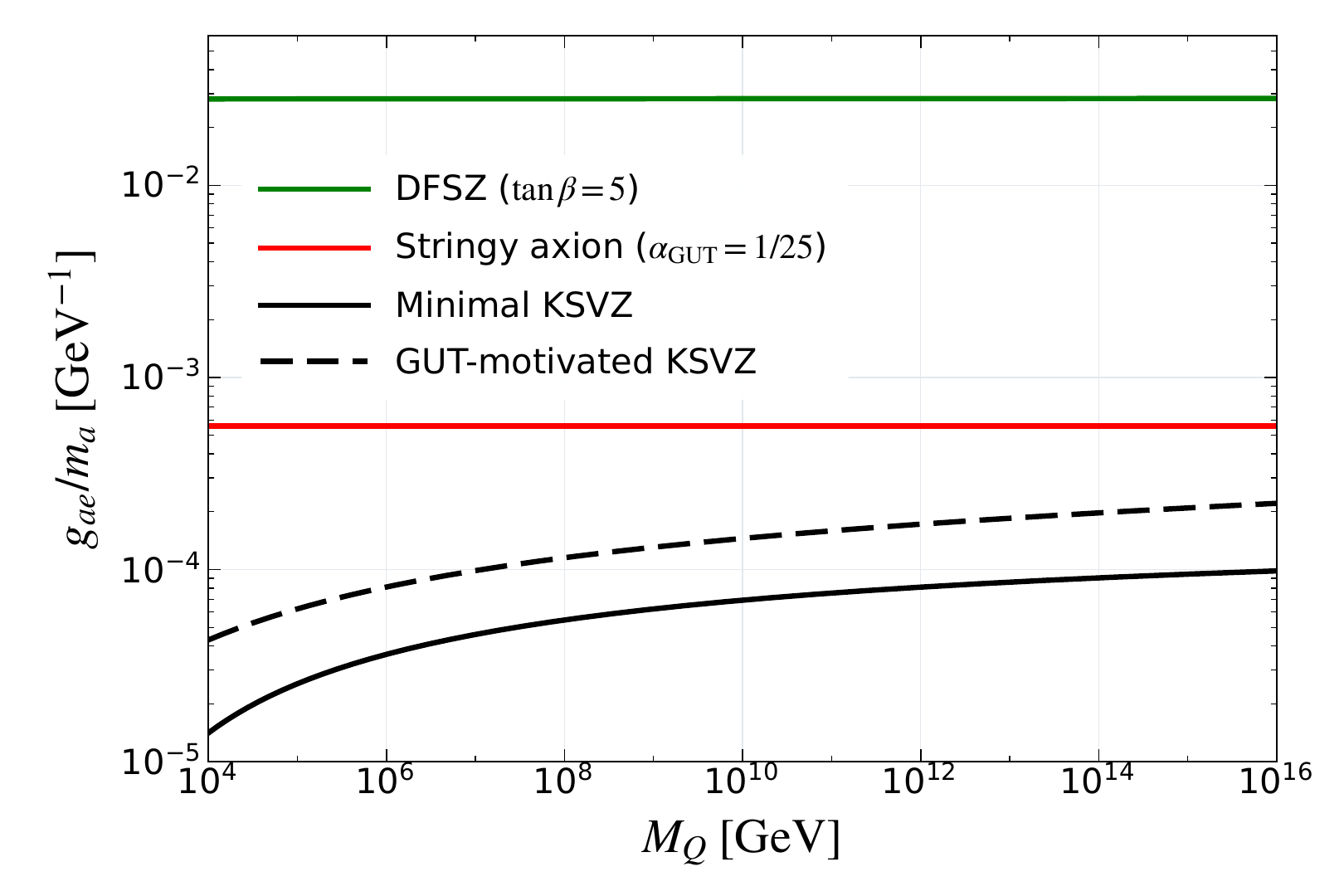}
 \caption{Predictions for $g_{ae}/m_a$ in different classes
of UV axion models.
The predictions for DFSZ and string-theoretic
extra-dimensional axions are independent of the
KSVZ quark mass $M_Q$ and are shown for comparison
with those for KSVZ axions.
For the DFSZ axion, we take the type-I model
(see, e.g., \cite{DiLuzio:2020wdo}) with
$\tan\beta=5$ as a benchmark.
For the string-theoretic extra-dimensional axion,
we use the estimate in Eq.~(\ref{stringCe}) with
$g_{\rm GUT}^2\simeq 1/2$ and $c_G=1$.
The dependence of $g_{ae}/m_a$ on $M_Q$ is
illustrated for two representative KSVZ models:
the minimal model with $c_W=c_B=0$ and the
GUT-motivated model with $c_G=c_W=3c_B/5$.}
 \label{gae over ma}
\end{figure}

In Fig.~\ref{gae over ma}, we show the predictions
for $g_{ae}/m_a$ as a function of the KSVZ quark
mass $M_Q$ in the minimal KSVZ model
($c_W=c_B=0$) and a GUT-motivated KSVZ model
($c_G=c_W=3c_B/5$).
For comparison, we also show the corresponding
predictions for a benchmark DFSZ axion with
$\tan\beta=5$ and a benchmark string-theoretic
extra-dimensional axion with $c_G=1$ and
$C_e\simeq g_{\rm GUT}^2/8\pi^2$, taking
$g_{\rm GUT}^2\simeq 1/2$.
For both the DFSZ and string-theoretic axion
benchmarks, radiative corrections to the
axion--electron coupling are neglected.

Our results suggest that an experimental
determination of $g_{ae}/m_a$ could not only
discriminate KSVZ axions from typical DFSZ and
string-theoretic extra-dimensional axions,
but also provide a means of probing the
order of magnitude of the KSVZ quark mass $M_Q$.
Realizing the latter possibility would require
the combined theoretical and experimental
uncertainty in $g_{ae}/m_a$ to be reduced to
the few-percent level. Achieving the required
theoretical precision would, in turn, call for
a complete NLO analysis, which is beyond the
scope of the present work.

For completeness, let us briefly discuss
the axion--photon coupling-to-mass ratio,
which, unlike $g_{ae}/m_a$, is determined
solely by the anomaly coefficient ratios
$c_W/c_G$ and $c_B/c_G$.
Defining the axion--photon coupling through
the effective interaction
\bea
{\cal L}_{a\gamma}
=-\frac{1}{4}g_{a\gamma\gamma}\,
a F_{\mu\nu}\widetilde F^{\mu\nu},
\eea
one obtains
\bea
\frac{g_{a\gamma\gamma}}{m_a}
\simeq
\frac{\alpha_{\rm em}}{2\pi f_\pi m_\pi}
\frac{1+z}{\sqrt{z}}
\left(\frac{c_W+c_B}{c_G}-1.92\right).
\eea
For the minimal and GUT-motivated KSVZ
axion models considered above, this yields
\bea
\left(\frac{g_{a\gamma\gamma}}{m_a}\right)_{\rm KSVZ}
\simeq
\begin{cases}
-0.39\,\mathrm{GeV}^{-2}
& (\mbox{Minimal}),\\
\phantom{-}0.15\,\mathrm{GeV}^{-2}
& (\mbox{GUT-motivated}).
\end{cases}
\eea
Thus, while the axion--photon coupling-to-mass
ratio $g_{a\gamma\gamma}/m_a$ probes the
anomaly structure of the underlying KSVZ
model, the axion--electron coupling-to-mass
ratio $g_{ae}/m_a$ can provide complementary
information on the mass scale of the
heavy KSVZ quarks.

It is worth noting, however, that
$g_{a\gamma\gamma}/m_a$ alone cannot
generally distinguish KSVZ axions from
other classes of axions.
Indeed, the conventional DFSZ model and
many string-theoretic extra-dimensional axion models predict
the same anomaly coefficient ratios
$c_W/c_G=1$ and $c_B/c_G=5/3$ as the
GUT-motivated KSVZ model, yielding
\bea
\left(\frac{g_{a\gamma\gamma}}{m_a}\right)_{\rm DFSZ,\,string}
\simeq 0.15\,\mathrm{GeV}^{-2}.
\eea
In the DFSZ model, these anomaly coefficient
ratios follow from the fact that the
PQ-charged SM quarks and leptons can be
organized into complete $SU(5)$ multiplets
$\mathbf{10}+\overline{\mathbf{5}}$
with compatible PQ charge assignments.
In many string-theoretic axion models,
the same anomaly structure can arise
from the unification of the SM gauge
interactions in either four or higher
dimensions \cite{Svrcek:2006yi,Agrawal:2024ejr}.
This common prediction for the axion--photon
coupling further highlights the importance
of the axion--electron coupling as a probe
of the UV origin of the QCD axion.

\section{conclusion} \label{sec:con}

In this work, we have presented a systematic
analysis of the axion--electron coupling in
KSVZ axion models.
Building on the recent observation
\cite{Bauer:2020jbp, Choi:2021kuy}
that the axion--electron coupling can be
dominated by a three-loop contribution
arising from the radiative generation of
the axion--Higgs coupling, we have identified
three potentially dominant contributions,
derived approximate RG-improved analytic
expressions for these contributions, and
compared their relative numerical importance.
We have also estimated the size of
potentially significant subleading corrections.
Finally, we have discussed the phenomenological
implications of our results, focusing on
two representative KSVZ axion models:
the minimal model with EW-singlet KSVZ quarks
and a GUT-motivated model in which the heavy
KSVZ fermions form complete $SU(5)$ multiplets.
Our results highlight the importance of the
axion--electron coupling as a probe of the
UV origin of the QCD axion, particularly
its potential to distinguish KSVZ axions
from typical DFSZ and string-theoretic extra-dimensional axions.

\vskip 0.5cm

\noindent{\bf Acknowledgements}

SHI thanks Kohsaku Tobioka for a helpful discussion to notice Diagram II in Fig.~\ref{diagrams}. This work was supported by IBS under the project code, IBS-R018-D1. 

%


 \end{document}